\documentclass[journal,10pt]{IEEEtran}

\usepackage{amsmath,amssymb,amsthm}
\usepackage{bm}
\usepackage{cite}
\usepackage{url}
\usepackage{microtype}
\usepackage{booktabs}
\usepackage{graphicx}
\usepackage{tikz}
\usepackage[acronym,nomain]{glossaries}

\newacronym{gh}{GH}{Gumbel--Hougaard}
\newacronym{snr}{SNR}{signal-to-noise ratio}
\newacronym{e2e}{E2E}{end-to-end}
\newacronym{srlg}{SRLG}{shared-risk link group}
\usetikzlibrary{arrows.meta,positioning,fit,backgrounds,calc}

\newcommand{\cG}{\mathcal{G}}
\newcommand{\cV}{\mathcal{V}}
\newcommand{\cE}{\mathcal{E}}
\newcommand{\Prb}{\mathbb{P}}
\newcommand{\E}{\mathbb{E}}
\newcommand{\out}{\mathrm{out}}
\newtheorem{proposition}{Proposition}
\theoremstyle{remark}
\newtheorem{remark}{Remark}
\newtheorem{assumption}{Assumption}

\title{Joint-Tail Diversity Analysis of Multihop Wireless Networks with Dependent Fading}

\begin{document}

\author{%
Ali~Izadimoein,~\IEEEmembership{Graduate Student Member,~IEEE,}
Eduard~Axel~Jorswieck,~\IEEEmembership{Fellow,~IEEE,}
Prathapasinghe~Dharmawansa,
and~Nurul~Huda~Mahmood,~\IEEEmembership{Member,~IEEE}%
\thanks{Ali Izadimoein, Prathapasinghe Dharmawansa, and Nurul Huda Mahmood
are with the Centre for Wireless Communications, University of Oulu,
90570 Oulu, Finland
(e-mail: \{ali.izadimoein, prathapasinghe.kaluwadevage,
nurulhuda.mahmood\}@oulu.fi).}%
\thanks{Eduard Axel Jorswieck is with the Institute for Communications
Technology, TU Braunschweig, 38106 Braunschweig, Germany
(e-mail: e.jorswieck@tu-braunschweig.de).}%
}

\maketitle

\begin{abstract}
In multihop wireless networks, reliable communication depends on maintaining a source--destination path despite link failures caused by fading. Adding a wireless link does not always increase network diversity when dependent fading limits the joint behavior of a critical cut. We study multihop decode-and-forward networks by assigning a high-SNR joint-tail exponent to each cut failure event. When these exponents exist, the end-to-end diversity order is determined by the cut with the smallest exponent. Our model considers shared multiplicative attenuation, in which links in the same region experience a common attenuation factor together with independent residual fading. We show that the diversity contribution of a region increases with the link-specific fading orders only up to a cap imposed by the common factor. Consequently, dependence can reduce the diversity of a multi-link cut even when each link's marginal diversity order is unchanged. We derive exact link-addition diversity increments, a necessary-and-sufficient condition for strict gain, and a one-link selection rule accounting for new bottlenecks. The resulting diversity order can be computed through a finite collection of weighted minimum-cut problems. Independent, Gumbel--Hougaard, and Clayton dependence models are used as benchmarks, while Gamma and lognormal examples illustrate diversity saturation and finite-SNR effects.
\end{abstract}


\section{Introduction}
\label{sec:introduction}

Reliability and resilience are key objectives of future wireless systems, as emphasized in the IMT-2030 framework~\cite{itu2023imt2030}. In a multihop network, communication between the source and the destination requires at least one usable path. Thus, \gls{e2e} reliability depends on which links fail together. A new link can reduce the end-to-end outage probability more in one location than in another, even when its own failure probability is the same at both locations. For example, a common obstruction may cause several links to fail at the same time. If their failure disconnects the source from the destination, these links form a source--destination cut. A new link across this cut may fail with the existing links if it is exposed to the same obstruction. If the new link crosses the cut along a route that avoids the obstruction, it can preserve a source--destination path, provided the other links on that path remain usable. This example shows why, for two placements with the same link failure probability, the placement that avoids the shared obstruction can offer greater protection against end-to-end outage.

We study decode-and-forward multihop networks under dependent fading. Network outage occurs when no usable source--destination path exists. Two link placements can both lower the outage probability at a given \gls{snr}, yet the outage probability may decay faster with increasing SNR under one placement than under the other. We use the network diversity order to determine which link placements make the end-to-end outage probability decay faster at high SNR. For each source--destination cut, we characterize the probability that all its links fail together through a high-SNR exponent, termed its \emph{joint-tail cost}. When these exponents exist, the network diversity order equals the smallest joint-tail cost among all source--destination cuts. 

We focus on shared multiplicative attenuation, motivated by correlated shadowing and common propagation conditions~\cite{agrawal2009,yaghoubi2022weather}. Links in each region share an attenuation factor but have independent residual fading. Assuming a power-law lower tail for the shared factor, we show that it caps the diversity contribution of a region even when each link retains its marginal diversity order. We then determine when adding a link increases network diversity under this constraint. Independent, \gls{gh}, and Clayton dependence provide benchmarks. We also use lognormal common attenuation to illustrate how dependence can affect finite-SNR outage probability while preserving the asymptotic diversity order.

\section{Related Work}
\label{sec:related_work}

Minimum-cut arguments characterize diversity in multihop networks under independent fading~\cite{sreeram2008,sreeram2012dmt}. With dependent link states, however, marginal outage probabilities cannot determine simultaneous cut failures. Basaran et al.~\cite{basaran2022} analyze arbitrary topologies through outage polynomials and grouped correlated link states. Their work motivates distinguishing joint cut failure from marginal link outage, while ours characterizes high-SNR joint-outage exponents under specified continuous fading laws.

Copulas separate marginal fading behavior from dependence and have been used for diversity combining, outage, and redundancy analysis~\cite{ritcey2007,besser2020,izadimoein2025}. Lower-tail behavior of Archimedean copulas is studied in~\cite{charpentier2009,hua2011}, while multivariate tails along unequal marginal rates are examined in~\cite{wadsworth2013,tankov2016tails}. In particular, Tankov's weak tail dependence framework~\cite{tankov2016tails} characterizes logarithmic joint-tail decay along unequal marginal trajectories. We use these foundations to derive independent, \gls{gh}, and Clayton cut-exponent benchmarks. Bisht and Singh~\cite{bisht2019} combine minimal cuts, repair dynamics, and a \gls{gh} copula. In our earlier work~\cite{izadimoein2026copula}, we studied copula-based backup-path selection, whereas the present work addresses cut diversity and link-augmentation gains.

Correlated shadowing, shared blockage, and weather-induced attenuation can couple wireless links~\cite{agrawal2009,yaghoubi2022weather}; common interference can also induce dependence but is excluded here. We model propagation-induced dependence through shared multiplicative attenuation and independent residual fading. Our high-SNR analysis explicitly assumes a power-law lower tail for the common factor, characterizing the probability of severe attenuation near zero; this behavior is not implied by shared propagation conditions alone. Under this assumption, the common factor can limit joint diversity even when marginal link diversity orders remain unchanged. Lognormal common attenuation, which lacks a power-law lower tail, provides a separate finite-SNR comparison.

Ge and Jorswieck study link placement in diamond networks~\cite{ge2025diamond} and best- and worst-case reliability over joint link-state distributions compatible with prescribed marginals, including bridge additions~\cite{ge2026dependent}. Their setting concerns uncertainty over admissible dependence structures, whereas our fading law and candidate-link dependence are specified. This distinction permits link-augmentation analysis directly from the lower-tail parameters of the specified model.

Related work on nonadditive graph costs includes Coudert et al.~\cite{coudert2016srlg}, who study shortest paths, minimum cuts, and disjoint paths with \gls{srlg} costs based on the number of distinct shared-risk groups rather than individual edges. They also identify structural conditions permitting efficient solutions. Yang et al.~\cite{yang2016correlated} examine shortest-path and minimum-cut problems under deterministic and stochastic correlated link weights, establishing hardness for general deterministic cases and tractability under additional assumptions. Jegelka and Bilmes~\cite{jegelkabilmes2017} study cooperative graph cuts with submodular edge-set costs beyond additive weights, developing complexity results and optimization algorithms.

These studies provide foundations for dependent-failure modeling and nonadditive network optimization but do not establish how the lower tail of shared multiplicative attenuation determines source--destination cut diversity or diversity gains from link addition. In particular, marginal link orders cannot reveal whether another link in the same attenuation region improves network diversity. We address this gap by connecting propagation factors to nonadditive joint-tail cut costs, deriving exact link-augmentation conditions, and evaluating network diversity through weighted minimum-cut problems.

\medskip\noindent\textit{Contributions.}
\begin{itemize}

\item We derive the joint-tail cost of a source--destination cut under shared multiplicative attenuation with power-law lower tails. We show that the diversity contribution of a region increases with the link-specific fading orders only up to a limit imposed by the common factor. We also identify a regime in which the marginal diversity order of every link is preserved, while the diversity of a multi-link cut can still be reduced and the dominant cut can change.

\item We derive the exact diversity increment produced by a candidate link that joins an existing attenuation region. This result leads to a necessary-and-sufficient condition for a strict increase in the end-to-end diversity order and an exact one-link selection rule that accounts for cuts that may become limiting after link addition.

\item We show that the regional network diversity order can be computed using at most $2^J$ ordinary weighted minimum-cut problems for $J$ disjoint attenuation regions. The reduction enumerates cap and sum choices. The model supplies the weights and caps for link selection.

\item We compare the shared-attenuation model with independent, global \gls{gh}, and global Clayton dependence. Gamma examples confirm the predicted diversity saturation. In a layered example, shared attenuation reduces network diversity from $2$ to $1.5$. Independently attenuated bypasses increase it to $2$ or $2.5$, whereas a link sharing the saturated factor gives no diversity gain. Lognormal examples show that common attenuation can change finite-SNR outage without changing the polynomial diversity order. These results show that a design based only on marginal diversity orders can lead to a suboptimal link-placement decision.

\end{itemize}

\medskip\noindent\textit{Notation.}
Calligraphic letters denote sets or graphs, and $|\mathcal A|$ denotes the cardinality of a set $\mathcal A$. Bold lowercase letters denote vectors. The operators $\Prb(\cdot)$ and $\E[\cdot]$ denote probability and expectation, respectively. We use $(x)_+=\max\{x,0\}$. For a random variable $X$, $F_X$ denotes its cumulative distribution function. All logarithms are natural unless otherwise stated. Other symbols are defined when they are introduced.

\section{System Model and Joint-Tail Formulation}
\label{sec:system_model}

\medskip\noindent\textit{Network and link model.}

We model the network as a finite directed graph $\cG=(\cV,\cE)$. The source $s$ and destination $d$ are distinct nodes. We assume that at least one directed $s$--$d$ path exists. Parallel edges represent separate communication links.

We use a decode-and-forward model in which each hop is decoded separately~\cite{laneman2004}. Link transmissions are orthogonal, so there is no inter-link interference. We use decode-and-forward only to model successful decoding at each hop. The received SNR may differ across links. A link is usable when it supports its target rate. In the outage model, link $e$ supports its target rate $R_e$ (in bit/s/Hz) when $\log_2(1+\gamma_e)\geq R_e$. We keep $R_e>0$ fixed. It accounts for the link's share of transmission time, coding overhead, and the required end-to-end rate.

Communication succeeds if the usable links contain a directed $s$--$d$ path. Routing is assumed to know the current usable-link states before path selection, and these states remain fixed during the transmission attempt. The analysis therefore describes ideal adaptive routing with reliable link-state information. Under these assumptions, network outage occurs if and only if all links in at least one source--destination cut fail. We keep each link's share of transmission time and target rate fixed. Data are sent along one selected path, and signals from different links are not combined.

Let $\bar\gamma>0$ be the common average-SNR scale in linear units and $\gamma_e(\bar\gamma)$ the instantaneous received SNR on link $e$. The SNR threshold for the target spectral efficiency $R_e$ is $\gamma_e^{\mathrm{th}}=2^{R_e}-1$. 
The link-outage event is $A_e(\bar\gamma)=\{\gamma_e(\bar\gamma)<\gamma_e^{\mathrm{th}}\}$, with probability $u_e(\bar\gamma)=\Prb(A_e(\bar\gamma))$.

To characterize link-level reliability, we examine how rapidly the outage probability decreases as the average SNR increases. The marginal diversity order quantifies this high-SNR decay rate and represents the asymptotic negative slope of the outage-probability curve on a log-log scale. A larger diversity order therefore indicates a faster asymptotic reduction in link-outage probability, although it does not determine the absolute outage probability at a given finite SNR. We adopt the following standard logarithmic high-SNR characterization~\cite{wang2003parameterization}.

\begin{assumption}[Marginal diversity scaling]
\label{ass:marginal}
For every $e\in\cE$, the marginal outage exponent exists and satisfies
\begin{equation}
m_e
=
-\lim_{\bar\gamma\rightarrow\infty}
\frac{\log u_e(\bar\gamma)}{\log\bar\gamma}
\in(0,\infty).
\label{eq:marginal_scaling}
\end{equation}
Equivalently, $u_e(\bar\gamma)=
\bar\gamma^{-m_e+o(1)}$ as
$\bar\gamma\rightarrow\infty$.
\end{assumption}

The parameter $m_e$ denotes the marginal diversity order of link $e$, characterizing the asymptotic decay rate of its outage probability. Different links may have different diversity orders. We write $\bm m=(m_e)_{e\in\cE}$ and $\bm m_B=(m_e)_{e\in B}$ for any $B\subseteq\cE$, under a fixed ordering of the elements of $B$. For link $e_i$, we use $m_i:=m_{e_i}$.

As an example, consider $\gamma_e(\bar\gamma)=\bar\gamma X_e$, where $X_e$ is a normalized channel power gain with unit mean. Under Nakagami fading with shape parameter $\nu_e\geq1/2$, the corresponding high-SNR outage probability is~\cite{nakagami1960,wang2003parameterization}
\begin{equation*}
u_e(\bar\gamma)
=
\frac{\nu_e^{\nu_e-1}}{\Gamma(\nu_e)}
\left(
\frac{\gamma_e^{\mathrm{th}}}{\bar\gamma}
\right)^{\nu_e}
(1+o(1)),
\end{equation*}
where $\Gamma(\cdot)$ denotes the gamma function. Therefore, the marginal diversity order equals the Nakagami shape parameter, $m_e=\nu_e$. This example also satisfies the stronger asymptotic relation
$u_e(\bar\gamma)=a_e\bar\gamma^{-m_e}(1+o(1))$
with
\begin{equation*}
a_e
=
\frac{\nu_e^{\nu_e-1}}{\Gamma(\nu_e)}
(\gamma_e^{\mathrm{th}})^{\nu_e}.
\end{equation*}
The case $\nu_e=1$ corresponds to Rayleigh fading.

\medskip\noindent\textit{Remark (asymptotic notation).}
The two asymptotic expressions above characterize different levels of approximation. The term $o(1)$ in the exponent of $\bar\gamma^{-m_e+o(1)}$ represents a vanishing correction to the logarithmic decay rate. In contrast, $1+o(1)$ represents a multiplicative relative error. If $u_e(\bar\gamma)=a_e\bar\gamma^{-m_e}(1+o(1))$ with $a_e>0$, then taking logarithms and using $\log(1+o(1))=o(1)$ gives
\begin{equation*}
-\frac{\log u_e(\bar\gamma)}{\log\bar\gamma}
=
m_e-\frac{\log a_e+o(1)}{\log\bar\gamma}
\longrightarrow m_e.
\end{equation*}
Thus, the stronger multiplicative asymptotic relation implies Assumption~\ref{ass:marginal}, whereas the logarithmic scaling alone does not require a constant leading coefficient.

For any nonempty link set $B\subseteq\cE$, let
$p_B(\bar\gamma)\triangleq
\Prb\!\left(\bigcap_{e\in B}A_e(\bar\gamma)\right)$
denote the probability that all its links are simultaneously in outage.

\medskip\noindent\textit{Network outage and diversity objective.}\par\nopagebreak[4]

An $s$--$d$ edge cut is a set $C\subseteq\cE$ whose removal breaks all directed paths from $s$ to $d$. A cut is inclusion-minimal if none of its proper subsets is a cut. Every nonminimal cut contains an inclusion-minimal cut. If all links in the larger cut fail, all links in the smaller cut also fail. Hence, inclusion-minimal cuts are sufficient to characterize network outage.

Let $\mathfrak C_{sd}$ denote the set of all inclusion-minimal $s$--$d$ cuts. Since the network is finite and contains at least one directed $s$--$d$ path, $\mathfrak C_{sd}$ is finite and nonempty.

\begin{figure}[t]
\centering
\begin{tikzpicture}[
    >=Latex,
    vertex/.style={circle,draw,minimum size=7.5mm,inner sep=0pt,font=\small},
    link/.style={->,line width=0.8pt},
    cut/.style={dashed,line width=0.4pt,gray},
    every node/.style={font=\small}
]
\node[vertex] (s) at (0,0) {$s$};
\node[vertex] (v) at (3.0,0) {$v$};
\node[vertex] (d) at (6.0,0) {$d$};
\draw[link] (s) to[bend left=18] node[pos=0.68,above=1pt] {$e_1$} (v);
\draw[link] (s) to[bend right=18] node[pos=0.68,below=1pt] {$e_2$} (v);
\draw[link] (v) to[bend left=25] node[pos=0.68,above=1pt] {$e_3$} (d);
\draw[link] (v) -- node[pos=0.68,above=-0.5pt] {$e_4$} (d);
\draw[link] (v) to[bend right=25] node[pos=0.68,below=1pt] {$e_5$} (d);
\draw[cut] (1.50,-1.05) -- (1.50,1.05);
\node[black] at (1.50,1.32) {$C_1$};
\draw[cut] (4.50,-1.05) -- (4.50,1.05);
\node[black] at (4.50,1.32) {$C_2$};
\end{tikzpicture}
\caption{Example of a two-stage network with two inclusion-minimal $s$--$d$ cuts, $C_1=\{e_1,e_2\}$ and $C_2=\{e_3,e_4,e_5\}$.}
\label{fig:minimal_cut_example}
\end{figure}
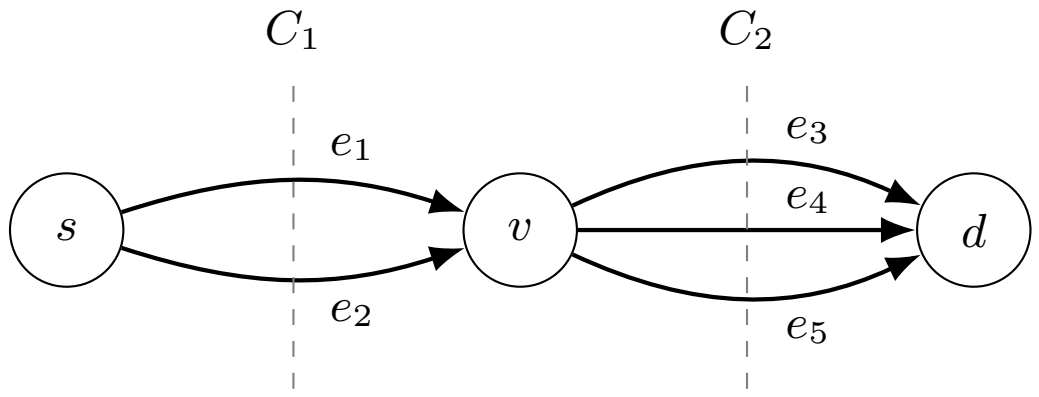

Fig.~\ref{fig:minimal_cut_example} shows the inclusion-minimal cuts of a two-stage network.

For each cut $C\in\mathfrak C_{sd}$, define its failure event as $F_C(\bar\gamma)=\bigcap_{e\in C}A_e(\bar\gamma)$, with probability $p_C(\bar\gamma)$.

The network is in outage when at least one cut fails. Thus, $O_{sd}(\bar\gamma)=\bigcup_{C\in\mathfrak C_{sd}}F_C(\bar\gamma)$, and the corresponding end-to-end outage probability is $P_{sd}^{\out}(\bar\gamma)=\Prb\!\left(O_{sd}(\bar\gamma)\right)$.

For any nonempty edge set $B\subseteq\cE$, define its simultaneous-outage exponent, which we call its \emph{joint-tail cost}, as
\begin{equation}
d_B=-\lim_{\bar\gamma\rightarrow\infty}\frac{\log p_B(\bar\gamma)}{\log\bar\gamma},
\label{eq:subset_diversity}
\end{equation}
when the limit exists in $[0,\infty]$. We use the convention $-\log 0=+\infty$.

A larger joint-tail exponent indicates a faster asymptotic decay of the corresponding outage probability. For a single link, $d_{\{e\}}=m_e$. For a source--destination cut $C\in\mathfrak C_{sd}$, the exponent $d_C$ represents its cut diversity order, characterizing the high-SNR decay rate of the probability that all links in $C$ fail simultaneously. Since network outage occurs when at least one source--destination cut fails, the end-to-end diversity order is determined by the cut with the smallest diversity exponent, provided that all cut exponents exist, as established in Section~\ref{sec:main_result}. The end-to-end diversity order is defined as
\begin{equation}
d_{sd}=-\lim_{\bar\gamma\rightarrow\infty}\frac{\log P_{sd}^{\out}(\bar\gamma)}{\log\bar\gamma},
\label{eq:network_diversity_definition}
\end{equation}
whenever the extended limit exists. 
As shown in Section~\ref{sec:main_result}, when all cut exponents exist, $d_{sd}=\min_{C\in\mathfrak C_{sd}}d_C$. Thus, the cut with the smallest joint-tail cost determines the asymptotic end-to-end reliability, even when failures among its constituent links are statistically dependent.

We allow $d_B=+\infty$. In this case, the simultaneous-outage probability decreases faster than every finite power of $\bar\gamma^{-1}$. The event may also become impossible for all sufficiently large SNR values.

\medskip\noindent\textit{Problem statement.}

Given the network and its dependence model, we seek the cut exponents $d_C$, the end-to-end diversity order $d_{sd}$, and the dominant cuts $\mathfrak C_\star=\operatorname*{arg\,min}_{C\in\mathfrak C_{sd}}d_C$.

 The main analytical question is how statistical dependence modifies the cut diversity orders relative to the additive prediction $\sum_{e\in C}m_e$ obtained under independent link failures with the same marginal diversity orders.

For a candidate link $e_0:i\to j$ with specified dependence on existing links, we hold their target rates and joint SNR law fixed and ask when $d_{sd}^{+}>d_{sd}$. For a finite candidate set, we seek the link yielding the largest diversity gain while accounting for cuts that may become limiting after augmentation.

\medskip\noindent\textit{Copula representation.}

A copula is a multivariate distribution function that characterizes the dependence among random variables separately from their marginal distributions~\cite{nelsen2006}. For a random vector $(X_1,\ldots,X_n)$ with continuous marginal CDFs $F_1,\ldots,F_n$, Sklar's theorem gives
\begin{equation*}
F_{X_1,\ldots,X_n}(x_1,\ldots,x_n)
=
\mathsf C\bigl(F_1(x_1),\ldots,F_n(x_n)\bigr),
\end{equation*}
where $\mathsf C$ is the unique copula associated with the joint distribution. In the considered wireless network, the random variables correspond to the received link SNRs, so the copula characterizes their statistical dependence independently of their marginal fading distributions.

\begin{assumption}[SNR-invariant dependence structure]
\label{ass:fixed_copula}
The marginal distributions of the link SNRs are continuous, and the copula of the joint link-SNR vector is independent of $\bar\gamma$.
\end{assumption}

Thus, increasing the average SNR changes the marginal link distributions but not their dependence structure. In particular, the parameters of the copula models considered below remain fixed as $\bar\gamma$ increases.

For each link $e\in\cE$, let $F_{e,\bar\gamma}$ denote the marginal CDF of $\gamma_e(\bar\gamma)$ and define $U_e(\bar\gamma)=F_{e,\bar\gamma}\!\left(\gamma_e(\bar\gamma)\right)$. By continuity of the marginal CDFs, each $U_e(\bar\gamma)$ is uniformly distributed on $[0,1]$. By Sklar's theorem, the joint distribution admits a unique copula, and Assumption~\ref{ass:fixed_copula} implies that this copula is the same for every $\bar\gamma$. We denote it by $\mathsf C_{\cE}$, so that $\Prb\!\left(U_e(\bar\gamma)\leq v_e,\ e\in\cE\right)=\mathsf C_{\cE}\!\left((v_e)_{e\in\cE}\right)$, for $(v_e)_{e\in\cE}\in[0,1]^{|\cE|}$.

For any nonempty link set $B\subseteq\cE$, let $\mathsf C_B$ denote the marginal copula of $\mathsf C_{\cE}$ corresponding to the links in $B$. Since $u_e(\bar\gamma)=F_{e,\bar\gamma}\!\left(\gamma_e^{\mathrm{th}}\right)$, the simultaneous-outage probability satisfies
\begin{equation}
p_B(\bar\gamma)=\mathsf C_B\!\left((u_e(\bar\gamma))_{e\in B}\right).
\label{eq:subset_outage_copula}
\end{equation}
As $\bar\gamma\to\infty$, the marginal outage probabilities approach zero. Hence, the high-SNR behavior of $p_B(\bar\gamma)$ is governed by the lower-tail behavior of $\mathsf C_B$ along the direction determined by the marginal outage probabilities.

\medskip\noindent\textit{Joint-tail cost.}

For a cut, the joint-tail cost $d_C$ is also its cut diversity order. Combining the definition of $d_B$ with~\eqref{eq:subset_outage_copula} gives the exact copula representation
\begin{equation}
d_B
=
-\lim_{\bar\gamma\to\infty}
\frac{\log \mathsf C_B\!\left((u_e(\bar\gamma))_{e\in B}\right)}
{\log\bar\gamma},
\label{eq:copula_tail_exponent}
\end{equation}
whenever the limit exists.

The vector $\bm m_B$ describes the logarithmic decay rates of the marginal outage probabilities. By Assumption~\ref{ass:marginal}, $-\log u_e(\bar\gamma)=m_e\log\bar\gamma+o(\log\bar\gamma)$.

For the benchmark copulas considered below, this logarithmic characterization is sufficient to determine the joint-outage exponent. More generally, for a fixed copula $\mathsf C_B$, the joint-outage exponent is determined by the logarithmic decay of $\mathsf C_B$ along $(\bar\gamma^{-m_e})_{e\in B}$, whenever that limit exists. We therefore retain~\eqref{eq:copula_tail_exponent} as the general definition and specialize it only when the lower-tail behavior of the chosen dependence model permits an explicit evaluation.

A joint outage requires all links in $B$ to be in outage. Therefore, $p_B\le\min_{e\in B}u_e$, which gives
\begin{equation}
d_B\ge\max_{e\in B}m_e.
\label{eq:marginal_lower_bound}
\end{equation}
Also, if $\varnothing\ne B_1\subseteq B_2$, then $p_{B_2}\le p_{B_1}$ and $d_{B_1}\le d_{B_2}$ whenever both exponents exist. Thus, requiring more links to fail together cannot reduce the joint-tail cost.

\medskip\noindent\textit{Lower-tail dependence and negative dependence.}

The framework permits arbitrary dependence whenever the required cut exponents exist. The bivariate coefficient $\lambda_L=\lim_{u\downarrow0}\mathsf C(u,u)/u$ does not by itself determine joint-tail order~\cite{nelsen2006,charpentier2009,tankov2016tails}. In particular, this coefficient alone does not determine the joint-outage exponent when marginal outage probabilities decrease at different rates. It also does not describe the joint lower-tail behavior of more than two links. For the network diversity problem, the relevant quantity is therefore the full outage trajectory in \eqref{eq:copula_tail_exponent}; the \gls{gh} and Clayton benchmarks in Section~\ref{sec:benchmarks} illustrate this distinction explicitly.

If negative dependence gives $p_B(\bar\gamma)\le\prod_{e\in B}u_e(\bar\gamma)$ at sufficiently large SNR, then $d_B\ge\sum_{e\in B}m_e$ whenever its exponent exists.

More generally, assuming $p_B(\bar\gamma)>0$ for all sufficiently large $\bar\gamma$, define
\begin{equation}
R_B(\bar\gamma)
=
\frac{p_B(\bar\gamma)}
{\prod_{e\in B}u_e(\bar\gamma)}.
\label{eq:dependence_ratio}
\end{equation}
Using Assumption~\ref{ass:marginal},
\begin{equation}
-\frac{\log p_B(\bar\gamma)}{\log\bar\gamma}
=
\sum_{e\in B}m_e
-
\frac{\log R_B(\bar\gamma)}{\log\bar\gamma}
+o(1).
\label{eq:dependence_ratio_exponent}
\end{equation}

\begin{proposition}[Dependence-induced diversity shift]
\label{prop:dependence_shift}
Under Assumption~\ref{ass:marginal}, consider a nonempty link set $B$ for which $p_B(\bar\gamma)>0$ at all sufficiently large SNR values. The joint-tail exponent $d_B$ exists in $[0,\infty]$ if and only if
$\lambda_B=\lim_{\bar\gamma\to\infty}
\frac{\log R_B(\bar\gamma)}{\log\bar\gamma}$
exists in $[-\infty,\infty)$. In this case,
\begin{equation}
d_B=\sum_{e\in B}m_e-\lambda_B.
\label{eq:dependence_shift}
\end{equation}
In particular, the independent-link diversity exponent is preserved if and only if $\lambda_B=0$, equivalently,
$R_B(\bar\gamma)=\bar\gamma^{o(1)}$.
\end{proposition}

\begin{proof}
By the definition of $R_B(\bar\gamma)$,
\[
\log p_B(\bar\gamma)
=
\sum_{e\in B}\log u_e(\bar\gamma)
+
\log R_B(\bar\gamma).
\]
Dividing by $-\log\bar\gamma$ and applying Assumption~\ref{ass:marginal} gives
\[
-\frac{\log p_B(\bar\gamma)}
{\log\bar\gamma}
=
\sum_{e\in B}m_e
-
\frac{\log R_B(\bar\gamma)}
{\log\bar\gamma}
+o(1).
\]
Since the marginal exponents are finite, the stated limits exist together and satisfy~\eqref{eq:dependence_shift}.
\end{proof}

A positive $\lambda_B$ reduces the joint-tail exponent, whereas a negative value increases it. Thus, the relevant dependence characteristic is the asymptotic logarithmic growth rate of the simultaneous-outage ratio, rather than an ordinary correlation coefficient. If $p_B(\bar\gamma)=0$ for all sufficiently large SNR values, then $d_B=+\infty$ by definition.

\section{Joint-Tail Cuts and Regional Saturation}
\label{sec:main_result}

We first establish the relationship between joint-tail cut exponents and end-to-end diversity. We then derive the cut diversity under shared multiplicative attenuation and show how regional saturation can change the dominant cut even when the marginal link diversity orders remain unchanged.

\subsection{Network Diversity from Cut Exponents}

The following proposition relates end-to-end diversity to the joint-outage exponents of source--destination cuts, regardless of the fading dependence model.

\begin{proposition}[Network diversity from cut exponents]
\label{prop:joint_tail_min_cut}
Consider a finite directed network with at least one source--destination path. Suppose that the joint-tail exponent $d_C$ exists in $[0,\infty]$ for every inclusion-minimal source--destination cut $C\in\mathfrak C_{sd}$. Then the end-to-end diversity order exists and satisfies
\begin{equation}
d_{sd}
=
\min_{C\in\mathfrak C_{sd}}d_C.
\label{eq:joint_tail_min_cut}
\end{equation}
\end{proposition}

\begin{proof}

Network outage occurs if and only if at least one inclusion-minimal source--destination cut fails, i.e., $O_{sd}(\bar\gamma)=\bigcup_{C\in\mathfrak C_{sd}}F_C(\bar\gamma)$.

The corresponding outage probability satisfies
\[
\max_{C\in\mathfrak C_{sd}}p_C(\bar\gamma)
\leq
P_{sd}^{\out}(\bar\gamma)
\leq
\sum_{C\in\mathfrak C_{sd}}p_C(\bar\gamma).
\]
Since $\mathfrak C_{sd}$ is finite,
\[
P_{sd}^{\out}(\bar\gamma)
\leq
|\mathfrak C_{sd}|
\max_{C\in\mathfrak C_{sd}}p_C(\bar\gamma).
\]
The finite multiplicative factor
$|\mathfrak C_{sd}|$ does not affect the logarithmic high-SNR exponent. Consequently,
\[
-\lim_{\bar\gamma\to\infty}
\frac{\log P_{sd}^{\out}(\bar\gamma)}
{\log\bar\gamma}
=
\min_{C\in\mathfrak C_{sd}}
\left(
-\lim_{\bar\gamma\to\infty}
\frac{\log p_C(\bar\gamma)}
{\log\bar\gamma}
\right),
\]
where the equality also holds in the extended-real sense under the convention $-\log 0=+\infty$. This establishes~\eqref{eq:joint_tail_min_cut}.
\end{proof}

While the minimum-cut characterization is model-independent, dependence enters through the cut costs $d_C$, which need not be additive. We next characterize these costs under shared multiplicative attenuation.

\subsection{Shared-Attenuation Channel Model}
\label{subsec:shared_attenuation}

To model dependence arising from common propagation conditions, we adopt a multiplicative channel model combining shared attenuation and independent link-specific fading. The channel power gain of each link in a nonempty attenuation region $B\subseteq\cE$ is expressed as

\begin{equation}
G_e=S_BH_e,
\qquad e\in B,
\label{eq:common_attenuation_model}
\end{equation}
where $S_B>0$ is a common attenuation factor shared by all links in $B$ and $H_e>0$ is the residual link-specific power gain. The common factor models shared propagation conditions, such as blockage (Fig.~\ref{fig:layered_network}), correlated shadowing, or weather-induced attenuation~\cite{agrawal2009,yaghoubi2022weather}.

We assume that the $H_e$ are mutually independent and independent of $S_B$, and that all these gain distributions are fixed as $\bar\gamma$ increases. This isolates the dependence created by the shared factor and yields a tractable model for one physically interpretable source of inter-link dependence. Since scaling each gain by $\bar\gamma$ is a strictly increasing marginal transformation, the resulting link-SNR vector has an SNR-invariant copula, consistent with Assumption~\ref{ass:fixed_copula}.

Assume that $S_B$ and the $H_e$ have continuous distributions and, as $x\downarrow0$,
\begin{align}
\Prb(H_e\le x)
&=c_e x^{\nu_e}(1+o(1)), \nonumber\\
\Prb(S_B\le x)
&=c_B x^{\beta_B}(1+o(1)),
\label{eq:common_attenuation_tails}
\end{align}
where $c_e,c_B,\nu_e,\beta_B$ are positive constants. 
The parameter $\beta_B$ characterizes the lower-tail decay of the common attenuation factor. The assumed power-law behavior specifies the probability of severe common attenuation as the attenuation level approaches zero. This assumption enables an explicit characterization of the high-SNR diversity order and is not implied by statistical dependence alone.

\begin{proposition}[Common-attenuation cut exponent]
\label{prop:common_attenuation}
Under the model and independence assumptions above, let $b_e=\gamma_e^{\mathrm{th}}>0$ and $\gamma_e(\bar\gamma)=\bar\gamma S_BH_e$ for $e\in B$. Then, for every nonempty subset $D\subseteq B$, the simultaneous-outage exponent is
\begin{equation}
d_D^{\mathrm{com}}
=\min\!\left\{\beta_B,\sum_{e\in D}\nu_e\right\}.
\label{eq:common_attenuation_subset}
\end{equation}
The marginal diversity order of link $e\in B$ is
\begin{equation}
m_e=\min\{\beta_B,\nu_e\}.
\label{eq:common_attenuation_marginal}
\end{equation}
Therefore, if
\begin{equation}
\beta_B>\max_{e\in B}\nu_e,
\label{eq:common_factor_preserve_margins}
\end{equation}
then $m_e=\nu_e$ for every $e\in B$, while the joint-outage exponent of any nonempty $D\subseteq B$ is strictly smaller than $\sum_{e\in D}m_e$ whenever $\beta_B<\sum_{e\in D}m_e$.
\end{proposition}

\begin{proof} See Appendix~\ref{app:common_attenuation_proof}. \end{proof}

\begin{remark}[Boundary indices and logarithmic factors]
\label{rem:common_boundary}
At $\beta_B=\sum_{e\in D}\nu_e$ for a nonempty subset $D\subseteq B$, a logarithmic factor appears in the corresponding joint-outage probability under the stated power-law tail equivalences; the analogous marginal boundary is $\beta_B=\nu_e$. Such logarithmic, and more generally subpolynomial, factors do not change the diversity exponent in Assumption~\ref{ass:marginal}. Hence they do not alter the diversity orders in \eqref{eq:common_attenuation_subset}--\eqref{eq:common_attenuation_marginal}. The network exponent relation~\eqref{eq:joint_tail_min_cut} still applies whenever the relevant cut exponents exist, since its proof depends only on those exponents.
\end{remark}

Equation~\eqref{eq:common_attenuation_subset} has a simple interpretation. For a cut that crosses region \(B\) through a nonempty set of links \(D\), the link-specific fading contributes an exponent \(\sum_{e\in D}\nu_e\), while the common attenuation contributes an exponent \(\beta_B\). The smaller of these two values determines the diversity contribution of the region. Region \(B\) is saturated for the cut when \(\sum_{e\in D}\nu_e \ge \beta_B\).

Condition~\eqref{eq:common_factor_preserve_margins} describes when the common factor does not change the diversity order of any individual link, but it can still reduce the diversity order of a cut containing several links. Thus, dependence can change the overall network diversity even when all individual link diversity orders remain unchanged.

Now partition the edge set into $J$ disjoint common-attenuation regions $B_1,\ldots,B_J$ and an optional residual set $B_0$. Assume that the collections $(S_{B_j},(H_e:e\in B_j))$ are mutually independent, and that the residual gains are mutually independent and jointly independent of all these collections. Write $\beta_j:=\beta_{B_j}$, let $\nu_e$ be the link-specific order for $e\in B_j$, and let $m_e$ be the marginal order of a residual edge. Independence across regions gives
\begin{equation}
\begin{aligned}
d_C^{\mathrm{com}}
={}&\sum_{e\in C\cap B_0}m_e\\
&+\sum_{j=1}^{J}
\min\!\left\{\beta_j,\sum_{e\in C\cap B_j}\nu_e\right\}.
\end{aligned}
\label{eq:common_block_cut_cost}
\end{equation}

An empty regional intersection contributes zero. Under the margin-preserving conditions $\beta_j>\max_{e\in B_j}\nu_e$, one has $m_e=\nu_e$ on every regional edge. Combining~\eqref{eq:common_block_cut_cost} with the minimum-cut identity~\eqref{eq:joint_tail_min_cut}, the end-to-end diversity order is
\begin{equation}
d_{sd}^{\mathrm{com}}
=
\min_{C\in\mathfrak C_{sd}}d_C^{\mathrm{com}}.
\label{eq:common_network_diversity}
\end{equation}
Thus, shared attenuation can change the diversity-limiting cut even when all marginal link diversity orders remain unchanged.

\subsection{Analytical Dominant-Cut Switch}
\label{sec:analytical_switch}

In Fig.~\ref{fig:minimal_cut_example}, the two- and three-link bundles $C_1$ and $C_2$ have independent unit-order costs $2$ and $3$. Now let $C_2$ share an attenuation factor with $\nu_e=1$ and $\beta_2>1$, while the links in $C_1$ remain mutually independent and independent of the second region. 
All marginal orders remain one, but $d_{C_2}=\min\{\beta_2,3\}$ and $d_{sd}=\min\{2,\beta_2\}$.

Thus, $C_2$ is uniquely dominant for $1<\beta_2<2$, both cuts dominate at $\beta_2=2$, and $C_1$ is uniquely dominant for $\beta_2>2$. The example preserves marginal orders, although full marginal distributions and coefficients may change. It analytically demonstrates a cut switch that summing marginal orders cannot capture.

\section{Dependence-Aware Link Augmentation}
\label{sec:link_design}

 Building on the cut-diversity characterization in Section~\ref{sec:main_result}, we first establish when link addition strictly increases network diversity. We then specialize this condition to shared attenuation and derive an exact one-link selection rule.

\subsection{When Does an Added Link Increase Diversity?}
\label{subsec:link_addition_diversity}

Add $e_0:i\to j$ of marginal order $m_0>0$ to a network with $d_0=d_{sd}\in(0,\infty)$, preserving the original links' joint law. Let $\cG^+=(\cV,\cE\cup\{e_0\})$ and denote its diversity by $d_{sd}^+$. For a partition $S$ with $s\in S$, $d\notin S$, write $C_S=\delta_{\cG}^+(S)$ and $C_S^+=\delta_{\cG^+}^+(S)$.  A directed link $e_0:i\to j$ is said to cross a source--destination partition $S$ if $i\in S$ and $j\notin S$, meaning that it belongs to the outgoing cut of $S$. Accordingly, $C_S^+=C_S\cup\{e_0\}$ when the link crosses $S$, and $C_S^+=C_S$ otherwise. Each partition cut contains a minimal cut, and every minimal cut is an outgoing partition cut. Therefore the diversity can also be minimized over partitions. Define $\mathcal S_0=\{S\subseteq\cV:s\in S,\ d\notin S,\ d_{C_S}=d_0\}$.

\begin{proposition}[Strict diversity gain from an added link]
\label{prop:link_addition}
Assume that the original and augmented partition-cut exponents exist. Then $d_{sd}^+>d_0$ if and only if, for every $S\in\mathcal S_0$, $e_0$ crosses $S$ and $d_{C_S\cup\{e_0\}}>d_0$.
\end{proposition}

\begin{proof}
The original diversity order is the minimum of $d_{C_S}$ over all source--destination partitions $S$, while the augmented diversity order is the minimum of $d_{C_S^+}$. Since $C_S\subseteq C_S^+$, adding a link cannot decrease the exponent of any partition cut, and therefore $d_{C_S^+}\ge d_{C_S}$.

If a limiting partition $S\in\mathcal S_0$ is not crossed by the new link, then its cut is unchanged and its exponent remains $d_0$. The same is true if the link crosses $S$ but $d_{C_S\cup\{e_0\}}=d_0$. In either case, the augmented network still has a partition with exponent $d_0$, so $d_{sd}^+=d_0$.

Conversely, suppose that every $S\in\mathcal S_0$ is crossed by the new link and its exponent increases above $d_0$. Every other partition already has exponent strictly larger than $d_0$, and monotonicity ensures that its exponent cannot decrease after the link is added. Since the number of source--destination partitions is finite, all augmented partition-cut exponents are then strictly larger than $d_0$. Therefore, $d_{sd}^+>d_0$.
\end{proof}

\medskip\noindent\textit{Remark (crossing a limiting cut).}
Under dependent fading, a link can cross every limiting partition and still leave network diversity unchanged if even one of those cut exponents stays at $d_0$.

\subsection{Regional Saturation and One-Link Selection}
\label{subsec:regional_link_selection}

The common-factor model makes Proposition~\ref{prop:link_addition} explicit in terms of regional saturation. 
For a candidate link $\ell:i\to j$, define the indicator function $\chi_\ell(S)=\mathbf{1}_{\{i\in S,\,j\notin S\}}$, which equals one if the link crosses the outgoing cut of partition $S$ and zero otherwise. Assume that the original regional collections remain unchanged. If $\ell$ joins region $B_g$, its residual gain is independent of the existing gains and factors, with order $\nu_0>0$. Write $N_g(S)=\sum_{e\in C_S\cap B_g}\nu_e$ and $(x)_+=\max\{x,0\}$.

\begin{proposition}[Regional cost increment and link selection]
\label{prop:regional_link_selection}
For an independent added link, set $\Delta_\ell(S)=m_0$. For a link joining $B_g$, the increase in the cut exponent of a partition it crosses is
\begin{equation}
\Delta_\ell(S)=\min\{\nu_0,(\beta_g-N_g(S))_+\}.
\label{eq:regional_link_increment}
\end{equation}
For $0<d_0=d_{sd}<\infty$, the exact network diversity gain is
\begin{equation}
\begin{aligned}
&d_{sd}^{+}(\ell)-d_0\\
&\quad=\min_{S:\,s\in S,\,d\notin S}\bigl[
d_{C_S}-d_0+\chi_\ell(S)\Delta_\ell(S)\bigr].
\end{aligned}
\label{eq:regional_link_selection}
\end{equation}
Thus, a link joining $B_g$ gives a strict gain precisely when it crosses every $S\in\mathcal S_0$ and $N_g(S)<\beta_g$ for every such partition.
\end{proposition}

\begin{proof}
If the added link is independent of the existing links, it contributes its full diversity order $m_0$ to every cut that it crosses.

Now consider a link that joins region $B_g$. For a partition $S$, the regional contribution before adding the link is $\min\{\beta_g,N_g(S)\}$. If the new link crosses the partition, the regional contribution becomes $\min\{\beta_g,N_g(S)+\nu_0\}$. Hence, the increase in the cut exponent is $\min\{\beta_g,N_g(S)+\nu_0\}-\min\{\beta_g,N_g(S)\}$, which is equal to $\min\{\nu_0,(\beta_g-N_g(S))_+\}$ as stated in \eqref{eq:regional_link_increment}. If the new link does not cross the partition, its cut exponent is unchanged.

Therefore, the augmented exponent of partition $S$ is $d_{C_S}+\chi_\ell(S)\Delta_\ell(S)$. Minimizing this quantity over all source--destination partitions and subtracting $d_0$ gives \eqref{eq:regional_link_selection}.

Finally, Proposition~\ref{prop:link_addition} shows that a strict diversity gain requires every limiting partition to be crossed and to receive a positive increment. Since $\nu_0>0$, for a link joining $B_g$ this increment is positive exactly when $N_g(S)<\beta_g$. This proves the strict-gain condition.
\end{proof}

For $K$ equal-cost candidate links, \eqref{eq:regional_link_selection} identifies the link maximizing diversity gain, accounting for potential new bottlenecks. For example, suppose the two stages of a network have cut exponents $2$ and $3$, so the network diversity order is $2$. If an added link raises the first cut exponent to $4$ while the second remains at $3$, the second stage becomes the bottleneck. The network diversity order therefore rises by only one, from $2$ to $3$. By Proposition~\ref{prop:regional_cut_reduction}, candidate evaluation requires at most $K2^J$ weighted minimum-cut computations in addition to the original network calculation. This criterion maximizes diversity, not necessarily finite-SNR reliability.

\section{Computation and Benchmark Joint-Tail Laws}
\label{sec:benchmarks}
We first establish an exact minimum-cut reduction for the shared-attenuation model. We then examine independent, Gumbel--Hougaard, and Clayton dependence as benchmarks to clarify how different dependence structures affect network diversity and link-augmentation gains.

\subsection{Exact Regional Minimum-Cut Evaluation}
\label{subsec:regional_cut_reduction}

The capped-additive regional costs permit exact evaluation through weighted minimum cuts. Let $[J]=\{1,\ldots,J\}$. For each $A\subseteq[J]$, assign weights $w_e^{(A)}=m_e$ for $e\in B_0$, $w_e^{(A)}=\nu_e$ for $e\in B_j$ with $j\notin A$, and $w_e^{(A)}=0$ for $e\in B_j$ with $j\in A$. Let $\operatorname{mincut}_{sd}(\bm w^{(A)})$ denote the corresponding weighted $s$--$d$ minimum-cut value.

\begin{proposition}[Regional minimum-cut reduction]
\label{prop:regional_cut_reduction}
For the disjoint-region model,
\begin{equation}
\begin{aligned}
d_{sd}^{\mathrm{com}}=\min_{A\subseteq[J]}\biggl\{
\sum_{j\in A}\beta_j
+\operatorname{mincut}_{sd}(\bm w^{(A)})\biggr\}.
\end{aligned}
\label{eq:regional_cut_reduction}
\end{equation}
Thus, the network diversity order can be computed using at most $2^J$ ordinary weighted minimum-cut problems.
\end{proposition}

\begin{proof}
For each cut $C$, the contribution of region $B_j$ is $\min\{\beta_j,\sum_{e\in C\cap B_j}\nu_e\}$. For each region, this minimum can be represented by choosing either the constant branch $\beta_j$ or the additive branch $\sum_{e\in C\cap B_j}\nu_e$.

Let $A\subseteq[J]$ denote the set of regions for which the constant branch is selected. Then the cut cost can be written as
$d_C=\min_{A\subseteq[J]}\left\{\sum_{j\in A}\beta_j+\sum_{e\in C}w_e^{(A)}\right\}$.

The network diversity order is obtained by minimizing this expression over all source--destination cuts. Since both minimizations are over finite sets, their order can be exchanged. For a fixed $A$, minimizing $\sum_{e\in C}w_e^{(A)}$ over all source--destination cuts is an ordinary weighted minimum-cut problem. Therefore, \eqref{eq:regional_cut_reduction} follows.
\end{proof}

This reduction is useful when the number of physical regions is modest. Its complexity remains exponential in $J$, and regional membership must be retained; the problem does not reduce to a single weighted cut with marginal diversity orders as edge weights.

\subsection{Independent Fading}

Under independence, $p_B(\bar\gamma)=\prod_{e\in B}u_e(\bar\gamma)$. Hence, Assumption~\ref{ass:marginal} gives
\begin{equation}
d_B^{\mathrm{ind}}=\sum_{e\in B}m_e=\|\bm m_B\|_1.
\label{eq:independent_exponent}
\end{equation}

Applying \eqref{eq:joint_tail_min_cut} yields
\begin{equation}
d_{sd}^{\mathrm{ind}}=\min_{C\in\mathfrak C_{sd}}\sum_{e\in C}m_e.
\label{eq:weighted_min_cut}
\end{equation}
The network diversity order is therefore obtained through a weighted minimum-cut problem with edge weights $m_e$. For unit marginal diversity orders, this reduces to the minimum-cut cardinality, consistent with~\cite{sreeram2012dmt}.

\subsection{Global Gumbel Dependence}

For a global \gls{gh} copula with fixed parameter $\eta\geq1$~\cite{nelsen2006},
\begin{equation}
\mathsf C_B^{\mathrm{GH}}\!\left((v_e)_{e\in B}\right)=\exp\!\left[-\left(\sum_{e\in B}(-\log v_e)^\eta\right)^{1/\eta}\right],
\label{eq:gumbel_copula}
\end{equation}
for $v_e\in(0,1]$, with continuous extension to zero coordinates. At $\eta=1$, the \gls{gh} copula reduces to independence. For every fixed finite $\eta>1$, its conventional lower-tail dependence coefficient is zero, although its logarithmic joint lower-tail decay can still differ from independence~\cite{charpentier2009,tankov2016tails}.

For \eqref{eq:gumbel_copula} with fixed finite $\eta\ge1$, the exponent follows by substituting the marginal trajectory. From Assumption~\ref{ass:marginal},
\[
-\log u_e(\bar\gamma)
=m_e\log\bar\gamma+o(\log\bar\gamma).
\]
Writing $L=\log\bar\gamma$ and $\rho_B=(\sum_{e\in B}m_e^\eta)^{1/\eta}$, the $\ell_\eta$ norm of $(m_eL+o(L))_{e\in B}$ equals $\rho_BL+o(L)$. Therefore,
\begin{equation}
d_B^{\mathrm{GH}}=\rho_B=\left(\sum_{e\in B}m_e^\eta\right)^{1/\eta}=\|\bm m_B\|_\eta.
\label{eq:gumbel_exponent}
\end{equation}

Combining~\eqref{eq:gumbel_exponent} with the minimum-cut identity~\eqref{eq:joint_tail_min_cut}, and using the monotonicity of $x^{1/\eta}$ for $\eta\geq1$, the end-to-end diversity order becomes
\begin{equation}
d_{sd}^{\mathrm{GH}}
=
\left(
\min_{C\in\mathfrak C_{sd}}
\sum_{e\in C}m_e^\eta
\right)^{1/\eta}.
\label{eq:gumbel_weighted_min_cut}
\end{equation}
Thus, the Gumbel diversity order can be computed by solving a weighted minimum-cut problem with edge weights $m_e^\eta$ and raising the resulting minimum-cut value to the power $1/\eta$.

\subsection{Global Clayton Dependence}

For a global Clayton copula with fixed parameter $\theta>0$~\cite{nelsen2006},
\begin{equation}
\mathsf C_B^{\mathrm{Cl}}\!\left((v_e)_{e\in B}\right)
=
\left(
\sum_{e\in B}v_e^{-\theta}-|B|+1
\right)^{-1/\theta},
\label{eq:clayton_copula}
\end{equation}
for $v_e\in(0,1]$, with continuous extension to zero coordinates. The Clayton family exhibits lower-tail dependence~\cite{nelsen2006,charpentier2009}. Although it converges to the independence copula as $\theta\downarrow0$, the corresponding high-SNR diversity exponent need not converge to the independent-fading exponent, as explained below.

For fixed $\theta>0$, Assumption~\ref{ass:marginal} gives
\[
u_e(\bar\gamma)^{-\theta}
=
\bar\gamma^{\theta m_e+o(1)}.
\]
Defining $M_B=\max_{e\in B}m_e$, the finiteness of $B$ implies
\[
\sum_{e\in B}u_e(\bar\gamma)^{-\theta}
=
\bar\gamma^{\theta M_B+o(1)}.
\]
Substituting into~\eqref{eq:clayton_copula} yields
\begin{equation}
d_B^{\mathrm{Cl}}
=
M_B
=
\max_{e\in B}m_e
=
\|\bm m_B\|_\infty.
\label{eq:clayton_exponent}
\end{equation}
Applying the minimum-cut identity~\eqref{eq:joint_tail_min_cut}, the end-to-end diversity order is
\begin{equation}
d_{sd}^{\mathrm{Cl}}
=
\min_{C\in\mathfrak C_{sd}}
\max_{e\in C}m_e.
\label{eq:clayton_network_diversity}
\end{equation}
This is a bottleneck cut problem: adding a link to a cut does not increase its exponent if the added link's order does not exceed the existing maximum. For equal-order links, $d_{sd}^{\mathrm{Cl}}=m$ whenever an $s$--$d$ path exists, although redundancy can still reduce finite-SNR outage.

\begin{remark}[Noncommuting limits]
\label{rem:clayton_limits}
Consider $k>1$ identical links with marginal outage probability $u(\bar\gamma)=a\bar\gamma^{-m}(1+o(1))$. Under Clayton dependence,
\[
p_B^{\mathrm{Cl}}
=
(ku^{-\theta}-k+1)^{-1/\theta}.
\]
For fixed $\theta>0$, the high-SNR diversity exponent is $m$. However, taking $\theta\downarrow0$ first gives $p_B^{\mathrm{Cl}}\to u^k$, whose exponent is $km$. Thus, the high-SNR and independence limits do not commute: convergence of the copula to independence at fixed marginal probabilities does not imply convergence of the diversity order.
\end{remark}

Table~\ref{tab:cut_cost_summary} summarizes the joint-tail costs and the corresponding methods for computing the network diversity order.

\begin{table}[!t]
\centering
\small
\caption{Cut costs for the three benchmark copula models.}
\label{tab:cut_cost_summary}
\setlength{\tabcolsep}{3pt}
\begin{tabular}{@{}p{0.20\columnwidth}p{0.42\columnwidth}p{0.31\columnwidth}@{}}
\toprule
Model & Joint-tail cost $d_B$ & Network computation \\
\midrule
Independent & $\|\bm m_B\|_1=\sum_{e\in B}m_e$ & Weighted min-cut \\[2pt]
Gumbel & $\|\bm m_B\|_\eta=\left(\sum_{e\in B}m_e^\eta\right)^{1/\eta}$ & Weighted min-cut on $m_e^\eta$ \\[2pt]
Clayton & $\|\bm m_B\|_\infty=\max_{e\in B}m_e$ & Bottleneck cut problem \\
\bottomrule
\end{tabular}
\end{table}

\subsection{Comparison of the Three Models}

The three cut costs are given in~\eqref{eq:independent_exponent}, \eqref{eq:gumbel_exponent}, and~\eqref{eq:clayton_exponent}. For every positive vector $\bm m_B$ and finite $\eta\geq1$, the standard norm inequalities result in
\begin{equation}
\|\bm m_B\|_\infty
\leq
\|\bm m_B\|_\eta
\leq
\|\bm m_B\|_1.
\end{equation}

Taking the minimum over all inclusion-minimal source--destination cuts yields
\begin{equation}
d_{sd}^{\mathrm{Cl}}\leq d_{sd}^{\mathrm{GH}}(\eta)\leq d_{sd}^{\mathrm{ind}}.
\label{eq:benchmark_diversity_ordering}
\end{equation}
 The lower bound holds for any dependence structure with existing cut exponents, since $d_C\geq\max_{e\in C}m_e$ by~\eqref{eq:marginal_lower_bound}. However, the upper bound is specific to the considered dependence regimes. Under sufficiently strong negative lower-tail dependence, simultaneous cut failures can decay faster than under independence, resulting in a network diversity order exceeding $d_{sd}^{\mathrm{ind}}$.

The norm interpretation also describes how the Gumbel diversity order changes with $\eta$. For $1\leq\eta_1\leq\eta_2$, $\|\bm m_B\|_{\eta_2}\leq\|\bm m_B\|_{\eta_1}$ for every nonempty $B$. Therefore,
\begin{equation}
d_{sd}^{\mathrm{GH}}(\eta_2)\leq d_{sd}^{\mathrm{GH}}(\eta_1),
\label{eq:gumbel_monotonicity}
\end{equation}
so the Gumbel network diversity order is nonincreasing in $\eta$. At $\eta=1$, the Gumbel model reduces to independence, whereas $\lim_{\eta\to\infty}\|\bm m_B\|_\eta=\|\bm m_B\|_\infty$. Since the set of inclusion-minimal cuts is finite,
\begin{equation}
\lim_{\eta\to\infty}d_{sd}^{\mathrm{GH}}(\eta)=d_{sd}^{\mathrm{Cl}}.
\label{eq:gumbel_clayton_limit}
\end{equation}
The \gls{gh} copula~\eqref{eq:gumbel_copula} tends to $\min_{e\in B}v_e$ as $\eta\to\infty$. On multi-link cuts, this differs
from Clayton~\eqref{eq:clayton_copula} at fixed $\theta$, despite the exponent agreement in~\eqref{eq:gumbel_clayton_limit}.
The norm inequalities also quantify the gap between these regimes. For a cut $B$ with $|B|$ links,
\begin{equation}
\|\bm m_B\|_\infty\leq\|\bm m_B\|_\eta\leq|B|^{1/\eta}\|\bm m_B\|_\infty,
\label{eq:gumbel_clayton_cut_bound}
\end{equation}
and
\begin{equation}
|B|^{1/\eta-1}\|\bm m_B\|_1\leq\|\bm m_B\|_\eta\leq\|\bm m_B\|_1.
\label{eq:gumbel_independent_cut_bound}
\end{equation}
Thus, the difference between the Gumbel cut cost and its independent or Clayton counterpart depends jointly on the dependence parameter and the number of links in the cut.

Each \gls{gh} cut cost is continuous and nonincreasing in $\eta$, as is their finite minimum. The minimizing cut may switch when costs cross, with unchanged topology and marginal orders.

\subsection{Link-Addition Specializations for the Benchmark Models}

For a cut crossed as in Section~\ref{subsec:link_addition_diversity}, cost $d$ becomes $d+m_0$ (independence), $(d^\eta+m_0^\eta)^{1/\eta}$ (fixed global \gls{gh}), or $\max\{d,m_0\}$ (global Clayton). Under independence or fixed finite \gls{gh} dependence, crossing every $S\in\mathcal S_0$ is sufficient and necessary for strict diversity gain. Under fixed global Clayton dependence, one additionally needs $m_0>d_0$. An equal-order added link may therefore reduce the outage probability without increasing the diversity order.

An independent added link contributes its full diversity order $m_0$ to every cut that it crosses. If the link instead joins a Clayton dependence group $G_g$, a strict diversity gain requires that it crosses every limiting partition and satisfies
\[
m_0>\max_{e\in C_S\cap G_g} m_e,
\qquad S\in\mathcal S_0,
\]
where the maximum is taken as zero when $C_S\cap G_g$ is empty. Thus, the benefit of an added link depends on both where it is placed and which dependence group it belongs to.
Unlike these benchmark models, shared attenuation limits the diversity increment by the remaining regional capacity, as shown in~\eqref{eq:regional_link_increment}.

 \subsection{Redundancy without Diversity Gain}
\label{subsec:redundancy_without_diversity}

The diversity-order results above require only Assumption~\ref{ass:marginal}. To examine whether link redundancy can reduce outage probability without increasing diversity, we additionally assume the stronger marginal asymptotic relation
\begin{equation}
u_e(\bar\gamma)
=
a_e\bar\gamma^{-m_e}(1+o(1)),
\qquad a_e>0.
\label{eq:strong_marginal_asymptotic}
\end{equation}
The coefficient $a_e$ lets us quantify how much redundancy lowers outage even when the diversity order stays the same.

Under independent fading or fixed finite-parameter \gls{gh} dependence, adding a positive-order link to a simultaneous-failure set strictly increases its joint-tail exponent. In contrast, under Clayton dependence, \eqref{eq:strong_marginal_asymptotic} yields
\begin{equation}
p_B^{\mathrm{Cl}}
=
\left(
\sum_{\substack{e\in B\\m_e=M_B}}
a_e^{-\theta}
\right)^{-1/\theta}
\bar\gamma^{-M_B}(1+o(1)),
\label{eq:clayton_general_coefficient}
\end{equation}
where $M_B=\max_{e\in B}m_e$. Adding a link with marginal order below $M_B$ changes neither the exponent nor the leading coefficient, whereas adding one with order equal to $M_B$ reduces the leading coefficient without increasing diversity. Thus, link redundancy can improve asymptotic outage performance even when the diversity order remains unchanged.

For $k$ statistically identical links with $u=a\bar\gamma^{-m}(1+o(1))$,
\begin{equation}
p_C(\bar\gamma)=
\begin{cases}
a^k\bar\gamma^{-km}(1+o(1)),&\text{independent},\\
a^{k^{1/\eta}}\bar\gamma^{-mk^{1/\eta}}(1+o(1)),&\text{GH},\\
ak^{-1/\theta}\bar\gamma^{-m}(1+o(1)),&\text{Clayton}.
\end{cases}
\label{eq:equal_cut_asymptotics}
\end{equation}
Thus, Clayton redundancy improves the outage level through $k^{-1/\theta}$ while the diversity order remains $m$.

\subsection{Diversity Can Improve without Adding Physical Links}
\label{subsec:diversity_without_links}

Network diversity can increase without adding links when the dependence structure changes while topology and marginal fading distributions remain fixed. Shared shadowing, blockage, or weather can induce dependence, whereas distinct propagation conditions may yield approximately independent links. We model this through mutually independent dependence groups.

Partition the edge set into disjoint groups $G_1,\ldots,G_K$, and assume that, for every $\bar\gamma$, the fading vectors of different groups are mutually independent. Dependence within each group may be arbitrary, provided that the required joint-tail exponents exist. For a cut $C$, define $C^{(g)}=C\cap G_g$. Independence across groups gives
\begin{equation}
p_C(\bar\gamma)=\prod_{g:C^{(g)}\neq\varnothing}p_{C^{(g)}}(\bar\gamma),
\label{eq:grouped_cut_probability}
\end{equation}
and therefore
\begin{equation}
d_C=\sum_{g:C^{(g)}\neq\varnothing}d_{C^{(g)}}.
\label{eq:grouped_cut_exponent}
\end{equation}
 Under the assumed independence across groups, their diversity contributions are additive, while dependence determines the contribution within each group. The framework can also accommodate hierarchical dependence, where groups are statistically dependent, for example through an additional common attenuation factor. In this case, the intergroup joint-tail behavior must be specified to determine the overall cut exponent, rather than applying the additive rule in~\eqref{eq:grouped_cut_exponent}. Network diversity then follows from the minimum-cut identity~\eqref{eq:joint_tail_min_cut}.

For a nonempty group intersection $C^{(g)}$, the joint-tail exponents under the three benchmark models are given below,
where the Gumbel and Clayton parameters in group $G_g$ are fixed at $\eta_g \geq 1$ and $\theta_g > 0$, respectively.

\begin{equation}
d_{C^{(g)}}=\begin{cases}\displaystyle\sum_{e\in C^{(g)}}m_e,&\text{independent},\\[6pt]\displaystyle\left(\sum_{e\in C^{(g)}}m_e^{\eta_g}\right)^{1/\eta_g},&\text{Gumbel},\\[7pt]\displaystyle\max_{e\in C^{(g)}}m_e,&\text{Clayton}.\end{cases}
\label{eq:within_group_exponents}
\end{equation}

For equal-order links with marginal diversity $m$, let $k_g=|C^{(g)}|$. Then
\begin{equation}
d_C=\begin{cases}\displaystyle m\sum_g k_g,&\text{independent},\\[6pt]\displaystyle m\sum_{g:C^{(g)}\neq\varnothing}k_g^{1/\eta_g},&\text{Gumbel groups},\\[7pt]\displaystyle mN_C,&\text{Clayton groups},\end{cases}
\label{eq:equal_grouped_cut_exponents}
\end{equation}
where
\[
N_C=\left|\{g:C^{(g)}\neq\varnothing\}\right|
\]
is the number of independent groups represented in the cut.

The Clayton case gives a simple interpretation. Several equal-order links in the same dependence group contribute only $m$, regardless of how many such links are present. In contrast, links in different independent groups contribute additively. Consequently, the network diversity order is $d_{sd}=m\min_{C\in\mathfrak C_{sd}}N_C$. The total number of independent groups alone is therefore insufficient to determine diversity; their placement relative to the source--destination cuts also matters.

For finite-SNR evaluation, the same group factorization applies to intersections of cut-failure events. For any nonempty collection $\mathcal S\subseteq\mathfrak C_{sd}$, define $B_{\mathcal S}=\bigcup_{C\in\mathcal S}C$. Since the intersection of these cut-failure events occurs precisely when all links in $B_{\mathcal S}$ fail, inclusion--exclusion gives
\begin{equation}
\begin{aligned}
P_{sd}^{\out}
={}&\sum_{\emptyset\ne\mathcal S\subseteq\mathfrak C_{sd}}
(-1)^{|\mathcal S|+1}\\
&\quad\times
\prod_{g:B_{\mathcal S}\cap G_g\ne\varnothing}
p_{B_{\mathcal S}\cap G_g}.
\end{aligned}
\label{eq:grouped_exact_outage}
\end{equation}
This expression accounts for dependence between cut-failure events, including cuts that share links or intersect the same dependence group. We use it to evaluate the exact finite-SNR outage probabilities in the dependence-group placement experiment. Inclusion--exclusion is not needed to determine the diversity order, but its intersection terms can affect the leading outage coefficient.

A similar diversity improvement occurs under Gumbel dependence. If all groups use the same finite parameter $\eta$, then
\begin{equation}
\left(\sum_{e\in C}m_e^\eta\right)^{1/\eta}\leq\sum_{g:C^{(g)}\neq\varnothing}\left(\sum_{e\in C^{(g)}}m_e^\eta\right)^{1/\eta}\leq\sum_{e\in C}m_e.
\label{eq:grouped_gumbel_bounds}
\end{equation}
Thus, the cut diversity order under independent Gumbel groups lies between its value under global Gumbel dependence with the same parameter and its value under fully independent fading. Splitting an existing group into mutually independent subgroups, while retaining the same within-group Gumbel parameter, cannot decrease any cut diversity order. For $\eta>1$, the increase is strict for any cut that intersects at least two subgroups formed from one original group. For $\eta=1$, the links are already independent, so regrouping has no effect.

Under these group refinements, the network diversity order increases strictly if and only if every originally diversity-limiting cut improves. Indeed, all cut costs are nondecreasing, and the network has only finitely many inclusion-minimal cuts. Improving only some limiting cuts leaves the original diversity order unchanged.

\section{Numerical Results}
\label{sec:simulation}

We first evaluate regional diversity saturation and link augmentation under shared attenuation. A region's contribution to a cut's diversity stops increasing once the sum of the residual-fading orders of its links in that cut reaches the shared attenuation exponent. We then compare the results with the independent, \gls{gh}, and Clayton benchmarks.

Unless stated otherwise, $R_e=1$ bit/s/Hz, giving $\gamma_e^{\mathrm{th}}=1$. For Rayleigh fading with unit-mean exponential power gains, $u(\bar\gamma)=1-e^{-1/\bar\gamma}$ and $m_e=1$. We use $\eta=2$ for \gls{gh} and $\theta=2$ for Clayton.

We use exact finite-SNR expressions when available. For Monte Carlo estimates, we use the same random samples across SNR points and report 95\% confidence intervals at each point.

\begin{figure}[t]
\centering
\begin{tikzpicture}[
    >=Latex,
    vertex/.style={circle,draw,minimum size=4mm,
        inner sep=0pt,font=\scriptsize},
    link/.style={->,thin},
    shared/.style={->,dashed,thin}
]

\node[vertex] (s) at (0,0) {$s$};
\node[vertex] (a) at (1.1,0.55) {$a$};
\node[vertex] (b) at (1.1,-0.55) {$b$};
\node[vertex] (u) at (2.5,0.9) {$u$};
\node[vertex] (v) at (2.5,0) {$v$};
\node[vertex] (w) at (2.5,-0.9) {$w$};
\node[vertex] (d) at (3.6,0) {$d$};

\begin{scope}[on background layer]
    \filldraw[fill=gray!10,draw=gray,
        densely dotted,rounded corners=2pt]
        (1.35,-0.95) rectangle (2.25,0.95);

    \filldraw[fill=gray!35,draw=gray!70]
        (1.72,-0.85) rectangle (1.88,0.85);
\end{scope}

\node[font=\scriptsize,anchor=south]
    at (1.8,0.95) {$S$};

\foreach \xnode in {a,b}
    {\draw[link] (s) -- (\xnode);}

\foreach \xnode in {a,b}
    {\foreach \ynode in {u,v,w}
        {\draw[shared] (\xnode) -- (\ynode);}}

\foreach \ynode in {u,v,w}
    {\draw[link] (\ynode) -- (d);}

\end{tikzpicture}
\caption{Layered relay network. A common obstruction
illustrates the shared attenuation factor $S$ affecting
the dashed links; the remaining links are independent.}
\label{fig:layered_network}
\end{figure}
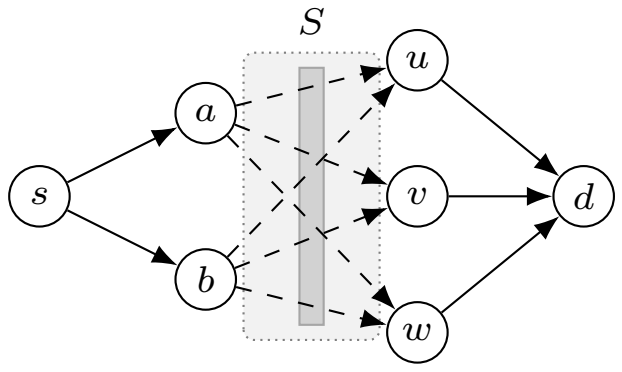

\emph{Dependence-Aware Link Placement.} Fig.~\ref{fig:layered_network} shows the fully connected relay network with layers $\{s\}$, $\{a,b\}$, $\{u,v,w\}$, and $\{d\}$. The six links between the relay layers share an attenuation factor $S\sim\mathrm{Gamma}(1.5,\text{rate }1.5)$. All link-specific gains are independent unit-mean exponentials and independent of $S$; the remaining links have independent exponential gains. Every link has marginal diversity order one. The source, interlayer, and destination cut costs are $2$, $1.5$, and $3$, respectively. Minimization over all cuts gives $d_{sd}=1.5$.

Replacing the shared factor by independent copies with the same distribution preserves every link's marginal gain distribution and increases network diversity to $2$. Summing marginal orders would identify the source cut as limiting, whereas the shared factor makes the interlayer cut limiting.

\begin{figure}[t]
\centering\includegraphics[width=0.83\columnwidth]{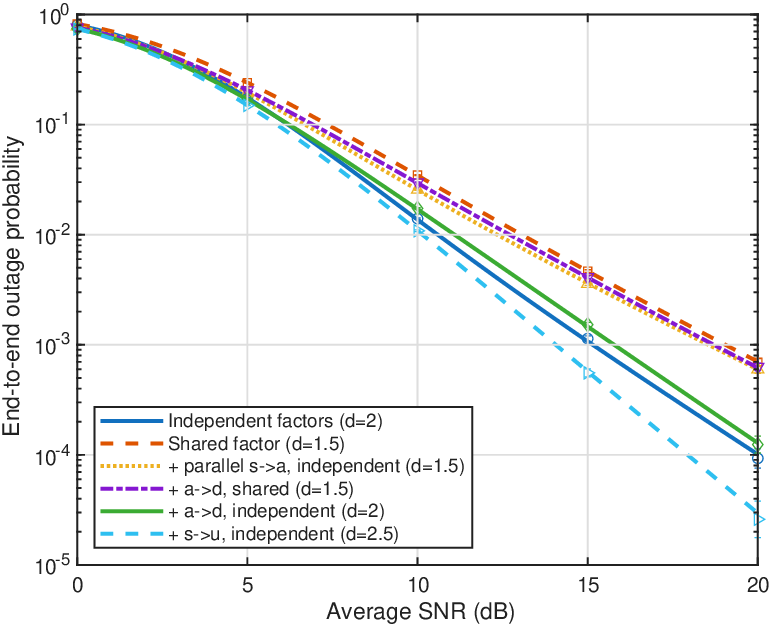}
\caption{End-to-end outage under shared attenuation and link additions. Lines: numerical integration; markers: Monte Carlo estimates with 95\% confidence intervals. Diversity orders are theoretical.}
\label{fig:layered_outage}
\end{figure}

Fig.~\ref{fig:layered_outage} compares link additions. An independent parallel $s\to a$ link leaves the interlayer bottleneck unchanged. A link $a\to d$ sharing $S$ also gives no diversity gain because the interlayer cost is saturated. Both retain $d_{sd}=1.5$. An independently attenuated $a\to d$ link increases diversity to $2$, making the source cut limiting. An independent $s\to u$ bypass increases diversity to $2.5$. Independent additions use fresh copies of $S$ and independent exponential residual gains.

We next compare the dependence models using the two-stage network in Fig.~\ref{fig:minimal_cut_example}. Its cuts are $C_1=\{e_1,e_2\}$ and $C_2=\{e_3,e_4,e_5\}$. When every link has the same marginal outage probability $u$, the probability that any $k$ links fail together is
\[
q_k=
\begin{cases}
u^k, & \text{independent},\\[2pt]
u^{k^{1/\eta}}, & \text{GH},\\[2pt]
\left(ku^{-\theta}-k+1\right)^{-1/\theta}, & \text{Clayton}.
\end{cases}
\]

The exact network outage probability is
$P_{sd}^{\out}=q_2+q_3-q_5$, 
where $q_5$ is the probability that both cuts fail. For $\eta=\theta=2$, the network diversity orders are $d_{sd}^{\mathrm{ind}}=2$, $d_{sd}^{\mathrm{GH}}=\sqrt{2}$, and $d_{sd}^{\mathrm{Cl}}=1$.
The topology, marginal fading distributions, and target rates are the same in all three cases.

For these parameter values, \gls{gh} and Clayton have the same pairwise Kendall correlation:
\[
\tau_{\mathrm{GH}}=1-\frac{1}{\eta}=\frac12,
\qquad
\tau_{\mathrm{Cl}}=\frac{\theta}{\theta+2}=\frac12.
\]
Their diversity orders are nevertheless different. Thus, pairwise rank correlation alone does not determine high-SNR reliability. The lower-tail dependence structure also matters.

We return to the two-stage network in Fig.~\ref{fig:minimal_cut_example} to illustrate how dependence can change the limiting cut. Consider the marginal diversity orders $\bm m=(1,4,2,2,3)$.

\begin{figure}[t]
\centering
\includegraphics[width=.95\columnwidth]{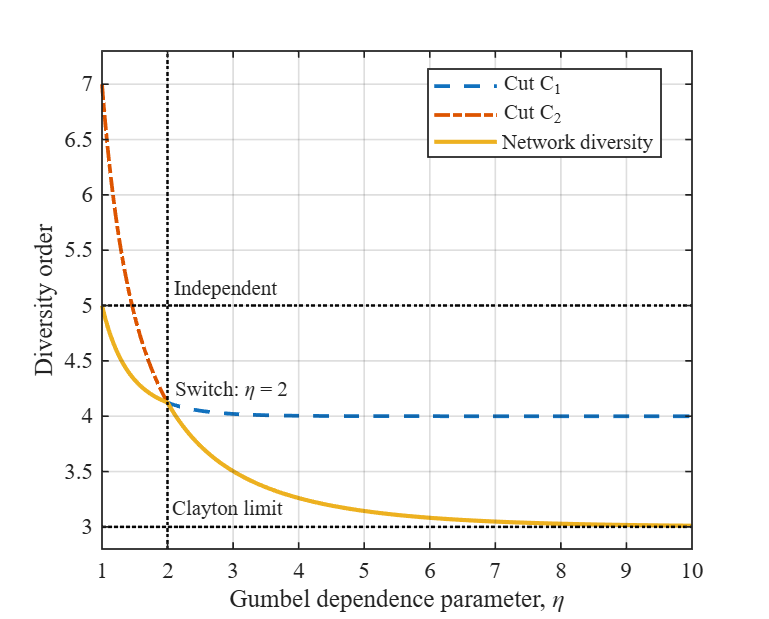}
\caption{\gls{gh} cut diversity orders for $\bm m=(1,4,2,2,3)$. The limiting cut changes at $\eta=2$.}
\label{fig:gumbel_cut_transition}
\end{figure}

Under \gls{gh} dependence, the cut diversity orders are
\begin{align}
d_{C_1}^{\mathrm{GH}}(\eta)
&=
\left(1+4^\eta\right)^{1/\eta},\\
d_{C_2}^{\mathrm{GH}}(\eta)
&=
\left(2^\eta+2^\eta+3^\eta\right)^{1/\eta}.
\end{align}
At $\eta=1$, the cut costs are $(5,7)$, so $C_1$ is limiting. At $\eta=2$, both costs equal $\sqrt{17}$. For $\eta>2$, $C_2$ becomes limiting. Fig.~\ref{fig:gumbel_cut_transition} shows this change. Only the dependence parameter changes; the topology and marginal diversity orders remain fixed.

For a single-hop network with $\lambda_{sd}$ parallel links, the only minimal cut contains all links. With unit-order Rayleigh marginals, the diversity orders are $d_{sd}^{\mathrm{ind}}=\lambda_{sd}$, $d_{sd}^{\mathrm{GH}}=\lambda_{sd}^{1/\eta}$, and $d_{sd}^{\mathrm{Cl}}=1$.

\begin{figure*}[t]
\centering
\includegraphics[width=0.9\textwidth]{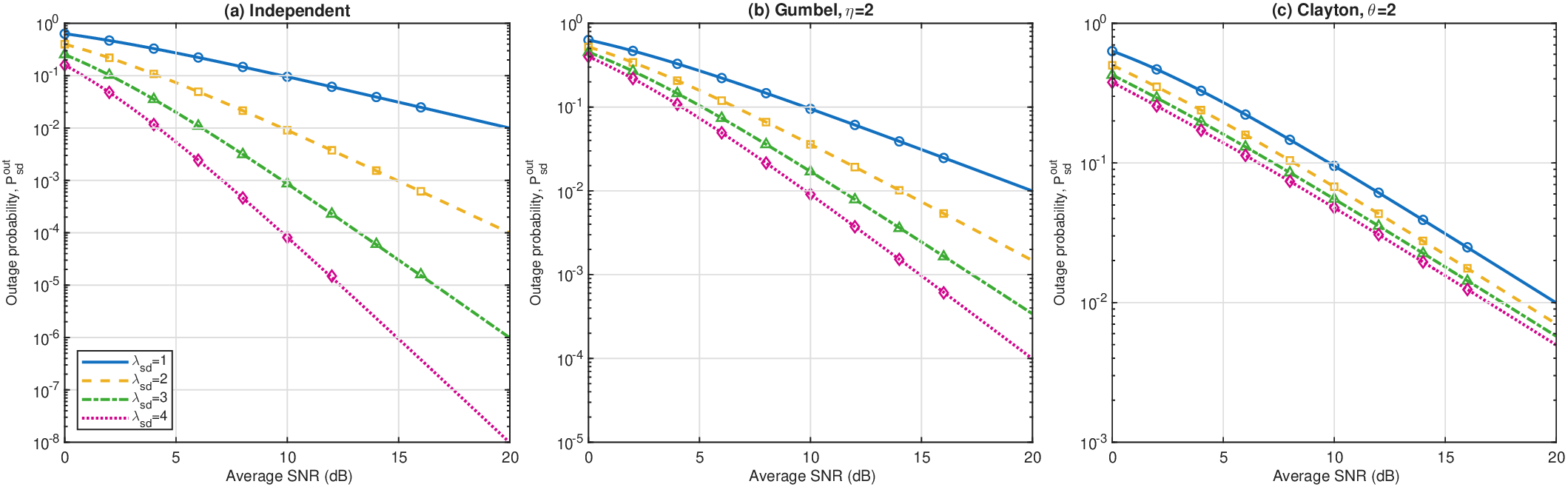}
\caption{Parallel-link outage under (a) independence, (b) \gls{gh} with $\eta=2$, and (c) Clayton with $\theta=2$. Rayleigh marginals and $R_e=1$ are used. Curves are exact. Markers are Monte Carlo estimates.}
\label{fig:redundancy_outage}
\end{figure*}

Fig.~\ref{fig:redundancy_outage} compares $\lambda_{sd}\in\{1,2,3,4\}$. Under independence, diversity increases linearly with the number of links. Under \gls{gh} with $\eta>1$, it increases more slowly. Under Clayton, additional links reduce outage without changing the high-SNR slope. The Monte Carlo estimates use $10^7$ samples.

 We finally consider a four-node directed diamond network with source $s$, destination $d$, intermediate nodes $a$ and $b$, and a directed cross-link $a\to b$, as shown in Fig.~\ref{fig:diamond_network}.
 
\begin{figure}[t]
\centering
\begin{tikzpicture}[
    >=Latex,
    vertex/.style={circle,draw,minimum size=6mm,
        inner sep=0pt},
    every node/.style={font=\small}
]

\node[vertex] (s) at (0,0) {$s$};
\node[vertex] (a) at (1.6,0.8) {$a$};
\node[vertex] (b) at (1.6,-0.8) {$b$};
\node[vertex] (d) at (3.2,0) {$d$};

\draw[->,dashed] (s) -- node[above left] {$e_1$} (a);
\draw[->] (s) -- node[below left] {$e_2$} (b);
\draw[->] (a) -- node[above right] {$e_3$} (d);
\draw[->,dashed] (b) -- node[below right] {$e_4$} (d);
\draw[->] (a) -- node[right] {$e_5$} (b);

\node[anchor=west,font=\scriptsize] at (3.65,0) {%
    \begin{tabular}{@{}lcc@{}}
        Cut & $d_C^{\mathrm{ind}}$ & $d_C^{\mathrm{com}}$\\
        \hline
        $\{e_1,e_2\}$     & $5$   & $5$\\
        $\{e_1,e_4\}$     & $\bm{4}$ & $\bm{3.5}$\\
        $\{e_3,e_4\}$     & $5$   & $5$\\
        $\{e_2,e_3,e_5\}$ & $8.5$ & $8.5$
    \end{tabular}
};

\end{tikzpicture}
\caption{Directed diamond network and its cut diversity
orders under independence and shared Gamma attenuation.
The dashed links share the common factor. Bold values
indicate the limiting cut.}
\label{fig:diamond_network}
\end{figure}
 This topology allows us to investigate overlapping cuts, unequal link diversity orders, and different dependence-group placements. Its links are
\[
\begin{aligned}
e_1&:s\rightarrow a, \qquad
e_2:s\rightarrow b,\\
e_3&:a\rightarrow d, \qquad
e_4:b\rightarrow d,\\
e_5&:a\rightarrow b.
\end{aligned}
\]
Its inclusion-minimal $s$--$d$ cuts are
$\{e_1,e_2\}$,
$\{e_1,e_4\}$,
$\{e_3,e_4\}$, and
$\{e_2,e_3,e_5\}$.

For the copula benchmarks, the links have unit-mean Nakagami-$m$ fading with marginal diversity orders $(m_1,m_2,m_3,m_4,m_5)=(1,4,2,3,2.5)$ and target rate $R_e=1$ bit/s/Hz.

We first test shared attenuation on this topology. We use the same values for the residual fading orders, $(\nu_1,\nu_2,\nu_3,\nu_4,\nu_5)=(1,4,2,3,2.5)$, and let only $e_1$ and $e_4$ share a factor. With $S\sim\mathrm{Gamma}(3.5,\text{rate }3.5)$, every link keeps its marginal diversity order. However, the diversity order of the cut $\{e_1,e_4\}$ decreases from four to $3.5$, reducing network diversity to $3.5$. Using independent copies of the factor restores network diversity to four while preserving the marginal gain distributions.

With $\log S\sim\mathcal N(-1/2,1)$, all negative moments are finite, so \eqref{eq:appendix_common_lower_N} and \eqref{eq:appendix_common_upper} give $d_D=\sum_{e\in D}\nu_e$ for the shared factor. Both models therefore have $d_{sd}=4$. At 20 dB, the outage probability is $1.8302\times10^{-4}$ in the shared model and $2.2503\times10^{-5}$ in the independent model. Table~\ref{tab:overlap_common_matched} compares the predicted diversity orders with the numerical slopes. The slopes measured at finite SNR can differ slightly from the high-SNR diversity orders.

\begin{table}[t]
\centering
\small
\setlength{\tabcolsep}{3pt}
\caption{Shared versus independent attenuation with matched marginals. Entries are $(d_{sd},\widehat d_{sd})$, with slopes from the 40 and 60 dB endpoints.}
\label{tab:overlap_common_matched}
\begin{tabular}{@{}lcc@{}}
\toprule
Factor & Shared & Independent \\
\midrule
Gamma $3.5$ & $(3.5,3.4882)$ & $(4,3.9892)$ \\
Lognormal & $(4,3.9915)$ & $(4,3.9973)$ \\
\bottomrule
\end{tabular}
\end{table}

For the diamond network, the cut $\{e_1,e_4\}$ attains the minimum under \gls{gh}, giving $d_{sd}^{\mathrm{GH}}(\eta)=(1+3^\eta)^{1/\eta}$ for $\eta\geq 1$. The diversity order is $4$ at $\eta=1$ (independence) and $\sqrt{10}$ at $\eta=2$. As $\eta\to\infty$, it tends to $3$, which equals the Clayton diversity order at $\theta=2$.

For the finite-SNR comparison, we calculate the exact network outage probability by applying inclusion--exclusion to the four cut-failure events:
\begin{equation}
P_{sd}^{\out}(\bar\gamma)
=
\sum_{\emptyset\neq\mathcal S\subseteq\mathfrak C_{sd}}
(-1)^{|\mathcal S|+1}
\mathsf C_{B_{\mathcal S}}
\left(
(u_e(\bar\gamma))_{e\in B_{\mathcal S}}
\right),
\label{eq:overlap_exact_outage}
\end{equation}
where $B_{\mathcal S}=\bigcup_{C\in\mathcal S}C$. Table~\ref{tab:overlap_slope_check} shows close agreement between the numerical slopes measured over 40--60 dB and the predicted diversity orders. This supports the cut-based result for overlapping cuts and unequal marginal orders.

\begin{table}[t]
\centering
\small
\caption{Diversity-order check for the network with overlapping cuts.}
\label{tab:overlap_slope_check}
\begin{tabular}{lcc}
\toprule
Dependence model & Predicted $d_{sd}$ & $\widehat d_{sd}$ \\
\midrule
Independent & $4$ & $4.0000$ \\
GH, $\eta=2$ & $\sqrt{10}\approx3.1623$ & $3.1648$ \\
Clayton, $\theta=2$ & $3$ & $3.0000$ \\
\bottomrule
\end{tabular}
\end{table}

To examine the placement of dependence groups, we return to the two-stage network with unit-order Rayleigh marginals. The groups are mutually independent, and each group has Clayton dependence with $\theta=2$. Global Clayton dependence gives $d_{sd}=1$, while full independence gives $d_{sd}=2$. We compare two groupings with the same group sizes:
\begin{itemize}
\item \emph{Grouping A}: $G_1=\{e_1,e_2,e_3\}$ and $G_2=\{e_4,e_5\}$. The cut diversity orders are $(d_{C_1},d_{C_2})=(1,2)$, so $d_{sd}=1$.
\item \emph{Grouping B}: $G_1=\{e_1,e_3,e_5\}$ and $G_2=\{e_2,e_4\}$. The cut diversity orders are $(d_{C_1},d_{C_2})=(2,2)$, so $d_{sd}=2$.
\end{itemize}

\begin{figure}[t]
\centering
\includegraphics[width=0.9\columnwidth]{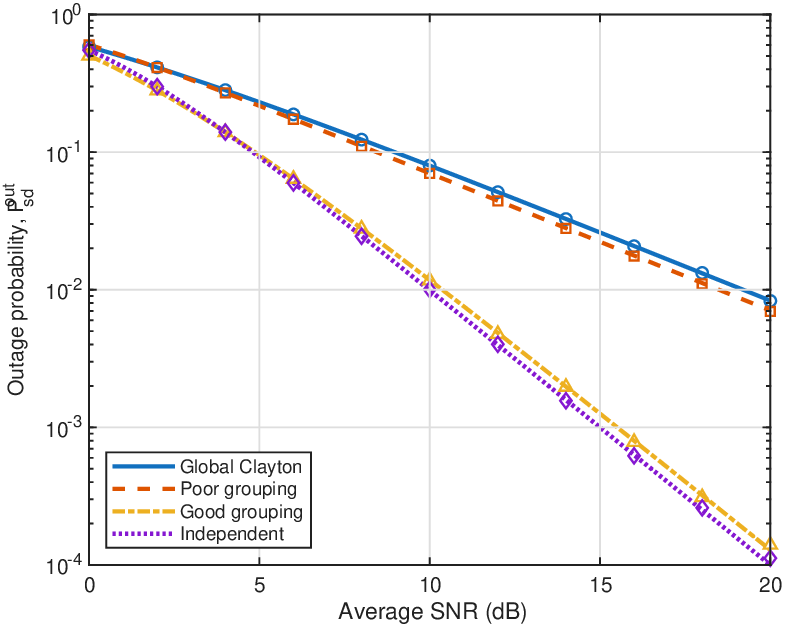}
\caption{Two-stage outage under global Clayton dependence, Groupings A and B, and full independence. The two groupings have identical group sizes but diversity orders $1$ and $2$. Curves are exact. Markers are Monte Carlo estimates.}
\label{fig:group_placement}
\end{figure}

Fig.~\ref{fig:group_placement} compares the exact probabilities from \eqref{eq:grouped_exact_outage} with Monte Carlo estimates using $10^6$ samples. The two groupings have the same number and sizes of groups, but different diversity orders. The difference comes from how the groups intersect the source--destination cuts. Statistical separation increases network diversity only when it increases the cost of every limiting cut.

\section{Conclusion}
\label{sec:conclusion}

This paper studied diversity and link addition in multihop wireless networks with dependent fading. Network diversity is the minimum joint-tail cut cost whenever the cut exponents exist. Under shared multiplicative attenuation, each region contributes the capped cost $\min\{\beta_j,\sum\nu_e\}$. This can reduce network diversity even when every link keeps its marginal diversity order.

An added link increases network diversity if and only if it crosses every originally limiting partition and increases each cut's cost. A link sharing a saturated factor cannot increase that regional cost, while an independent link can still increase the cost of a crossed cut. The Gamma results support the saturation law, while the lognormal results distinguish finite-SNR outage effects from diversity gains. Open challenges include scalability in dense urban networks, mobility-induced time-varying dependence, and empirical validation of the predicted joint-tail exponents.

\appendices

\section{Proof of Proposition~\ref{prop:common_attenuation}}
\label{app:common_attenuation_proof}

Fix a nonempty subset $D\subseteq B$ and define
$N_D=\sum_{e\in D}\nu_e$ and
$d_*=\min\{\beta_B,N_D\}$.
With $t=\bar\gamma^{-1}$, write
\begin{equation}
\widetilde p_D(t)
=\Prb\!\left(S_BH_e\leq b_et,\ e\in D\right).
\label{eq:appendix_common_probability}
\end{equation}
We prove
\begin{equation}
\lim_{t\downarrow0}
\frac{\log\widetilde p_D(t)}{\log t}=d_*.
\label{eq:appendix_common_target}
\end{equation}

We first establish lower bounds for the common-factor and residual-fading mechanisms. The event $S_B\leq t$ with $H_e\leq b_e$ for all $e\in D$ implies simultaneous outage. By independence,
\begin{equation}
\widetilde p_D(t)
\geq F_{S_B}(t)\prod_{e\in D}F_{H_e}(b_e)
\geq c_1t^{\beta_B}
\label{eq:appendix_common_lower_beta}
\end{equation}
for sufficiently small $t$ and some $c_1>0$.

Similarly, $S_B\leq1$ and $H_e\leq b_et$ for all $e\in D$ imply simultaneous outage. Using the residual-fading tail equivalences,
\begin{equation}
\begin{aligned}
\widetilde p_D(t)
&\geq F_{S_B}(1)\prod_{e\in D}F_{H_e}(b_et)\\
&=F_{S_B}(1)
\left(\prod_{e\in D}c_eb_e^{\nu_e}\right)
t^{N_D}(1+o(1))\\
&\geq c_2t^{N_D}
\end{aligned}
\label{eq:appendix_common_lower_N}
\end{equation}
for sufficiently small $t$ and some $c_2>0$. Combining the two bounds gives
$\widetilde p_D(t)\geq c\,t^{d_*}$
for some $c>0$ and all sufficiently small $t$.

For the reverse bound, conditioning on $S_B$ yields
\begin{equation}
\widetilde p_D(t)
=\E\!\left[
\prod_{e\in D}
F_{H_e}\!\left(\frac{b_et}{S_B}\right)
\right].
\label{eq:appendix_common_conditioning}
\end{equation}
The lower-tail equivalences imply
$F_{H_e}(b_ex)\leq K_e\min\{1,x^{\nu_e}\}$
for suitable finite $K_e$ and every $x>0$. Consequently, for every $x>0$,
$\prod_{e\in D}F_{H_e}(b_ex)
\leq K\min\{1,x^{N_D}\}$
for some finite $K>0$.

Choose $0<q<d_*$. Since $q<N_D$,
$\min\{1,x^{N_D}\}\leq x^q$ for every $x>0$.
Moreover, $q<\beta_B$ and
$F_{S_B}(x)\sim c_Bx^{\beta_B}$ as $x\downarrow0$
imply
\begin{equation}
\E[S_B^{-q}]<\infty.
\label{eq:appendix_common_negative_moment}
\end{equation}
Applying these inequalities to
\eqref{eq:appendix_common_conditioning} gives
\begin{equation}
\widetilde p_D(t)
\leq Kt^q\E[S_B^{-q}]
=C_qt^q,
\label{eq:appendix_common_upper}
\end{equation}
where $C_q>0$ is finite.

Combining the bounds, for every $q\in(0,d_*)$
and all sufficiently small $t$,
\begin{equation}
c\,t^{d_*}
\leq\widetilde p_D(t)\leq C_qt^q.
\label{eq:appendix_common_sandwich}
\end{equation}
Since $\log t<0$,
\[
q\leq
\liminf_{t\downarrow0}
\frac{\log\widetilde p_D(t)}{\log t}
\leq
\limsup_{t\downarrow0}
\frac{\log\widetilde p_D(t)}{\log t}
\leq d_*.
\]
Letting $q\uparrow d_*$ establishes
\eqref{eq:appendix_common_target} and hence
$d_D^{\mathrm{com}}
=\min\{\beta_B,\sum_{e\in D}\nu_e\}$,
proving~\eqref{eq:common_attenuation_subset}.
Taking $D=\{e\}$ gives
$m_e=\min\{\beta_B,\nu_e\}$,
proving~\eqref{eq:common_attenuation_marginal}.

\section*{Acknowledgment}
This work was partially supported by Research Council of Finland funded
projects ReWin-6G (Grant Number 357120), 6G-Concorse (Grant Number 359850)
and 6G Flagship (Grant Number 369116).

\bibliographystyle{IEEEtran}
\bibliography{references}

\end{document}